\documentclass[onecolumn,secnumarabic,amssymb,nobibnotes, aps, prd]{revtex4-2}

\usepackage{graphicx}
\usepackage{natbib}
\usepackage{url}
\usepackage{textcase}
\usepackage{xcolor}
\usepackage{bm}
\usepackage[normalem]{ulem}
\usepackage{gensymb}
\usepackage{comment}
\usepackage{braket}

\def \bii{BiI$_{3}$} 
\def \Fref{Fig.~\ref}

\begin{document}
\title{Mapping the rich exciton landscape in the layered BiI$_3$: Bright, Dark, and Defect-Bound States}

\author{Valentina Gosetti$^{1,2*}$  , Halyna Okrepka$^{3}$, Lorenzo Franzini$^{1,2}$, Selene Mor$^{1,2}$, Matteo Cossetto$^{1,2,4}$, Jorge Cervantes-Villanueva$^{5}$, Fulvio Paleari$^{6}$, Davide Sangalli$^{7}$, Alejandro Molina-Sánchez$^{8}$, Simon Mellaerts$^{9,10}$, Jin Won Seo$^{10}$, Masaru Kuno$^{3,11}$, Stefania Pagliara$^{1,2}$}

\email[corresponding author: ]{valentina.gosetti@unicatt.it}

\address{$^1$Department of Mathematics and Physics, Università Cattolica del Sacro Cuore, I-25121 Brescia, Italy}
\address{$^2$Interdisciplinary Laboratories for Advanced Materials Physics (I-LAMP), Universit\`a Cattolica, I-25121
Brescia, Italy}
\address{$^3$ Department of Chemistry and Biochemistry, University of Notre Dame, IN 46556, Notre Dame, US}
\address{$^4$ Department of Physics and Astronomy, KU Leuven, Celestijnenlaan 200D, 3001 Leuven, Belgium}
\address{$^5$ Department of Materials Science and Metallurgy, University of Cambridge, 27 Charles Babbage Road, Cambridge CB3 0FS, United Kingdom}
\address{$^6$ Istituto Nanoscienze – CNR, S3, Via G. Campi 213/A, 41125 Modena, Italy}
\address{$^{7}$ Istituto di Struttura della Materia-CNR (ISM-CNR), Area della Ricerca di Roma 1, Monterotondo Scalo, Italy}
\address{$^{8}$ Institute of Materials Science (ICMUV), University of Valencia,  Catedr\'{a}tico Beltr\'{a}n 2,  E-46980,  Valencia,  Spain}
\address{$^{9}$ Integrated Systems Laboratory, ETH Zurich, Zurich, Switzerland}
\address{$^{10}$ Department of Materials Engineering, KU Leuven, Kasteelpark Arenberg 44, 3001 Leuven, Belgium}
\address{$^{11}$ Department of Physics and Astronomy, University of Notre Dame, IN 46556, Notre Dame, US}

\date{\today}%

\begin{abstract}
The exciton response of van der Waals semiconductors is characterized by the coexistence of intrinsic bright and dark excitons and excitons localized by structural and chemical disorder.
The spectral overlap between these distinct exciton species poses the necessity for the interpretation of optical spectroscopy for the controlled exploitation of excitons in quantum technologies. In this work, we investigate this issue in bismuth triiodide (\bii), a layered semiconductor in which the reduced dielectric screening stabilizes strongly bound excitons at room temperature. Through a joint experimental and theoretical investigation, we unambiguously discriminate intrinsic exciton states from defect-bound excitons in an energy regime where dark excitons overlap spectrally with point-defect emission. 
These results suggest general criteria for resolving complex exciton spectra in van der Waals materials and highlight the competitive role of dark excitons and point-like defects as long-lived carrier reservoirs.
\end{abstract}

\maketitle



\section{Introduction}
The rich exciton landscape in van der Waals (vdW) semiconductors makes this class of materials an ideal platform for emerging quantum technologies, including quantum sensing, single-photon emission, and information storage \cite{Chernikov2014, Mak2016, WangG2018, Sie2015, Montblanch2023}. Depending on their degree of localization, excitons in vdW semiconductors can support complementary quantum functionalities: spatially extended excitons are promising for sensing applications through their sensitivity to environmental fluctuations, whereas localized excitons provide access to non-classical light emission and other quantum-optical functionalities \cite{Montblanch2023, WangG2018, Popert2022, Heckotter2024}. Exciton emission in vdW semiconductors generally comprises intrinsic bright excitons (dipole allowed optical transitions), intrinsic dark excitons (dipole forbidden), and extrinsic excitons bound to structural or chemical defects \cite{Chernikov2014, WangG2018, Tongay2016}.

Intrinsic excitons are highly sensitive to external perturbations, including temperature variations, electric and magnetic fields, lattice strain, and dielectric-environment fluctuations. Consequently, they naturally act as quantum probes, whose energy, linewidth, polarization, and dynamics encode detailed information about their surroundings \cite{Mak2016, WangG2018, Sie2015}. This sensitivity is particularly pronounced in layered materials, where the reduced dielectric screening leads to large exciton binding energies and sharp exciton resonances that remain well separated from the continuum states \cite{Chernikov2014}.\\
\indent Intrinsic dark excitons, arising from electron and hole momentum mismatch and spin–orbit coupling, obey intervalley selection rules and frequently constitute the lowest-energy exciton states in many vdW semiconductors \cite{Berghauser2014, Deilmann2017}. As a consequence, they form long-lived reservoirs that guide thermalization pathways and influence bright-excitons dynamics \cite{Berghauser2014, Deilmann2017}. Their radiative decay is partially suppressed,  resulting in an extended lifetime and a reduced linewidth broadening which are both highly desirable for sensing and quantum-state manipulation \cite{Berghauser2014, Deilmann2017, Molas2019}. Moreover, dark excitons can be activated through external fields, symmetry breaking, phonon-assisted processes, or coupling to nanophotonic cavities, enabling controlled readout and switching between bright and dark channels \cite{Berghauser2014, Deilmann2017, Molas2019, Ishii2019}. \\
\indent Extrinsic excitons are defect-bound excitons that can be localized either by extended disorder potentials, such as strain gradients, grain boundaries, and charge puddles, or by point defects, including vacancies, substitutional impurities, and interstitial atoms
\cite{Tongay2016, Amani2015, Chakraborty2015}. In the former case, excitons give rise to broad, spatially inhomogeneous emission bands, whereas in the latter case they exhibit narrow, spatially localized resonances that often spectrally overlap with intrinsic exciton transitions \cite{Tongay2016, Amani2015}. Of particular note, point defects in two-dimensional semiconductors have recently emerged as robust platforms for single-photon emission \cite{Loh2024, Amani2015, Chakraborty2015, Srivastava2015} and as potential resonant phonon cavities enabled by strong exciton–phonon coupling \cite{Brem2018, Molas2023, Mor2021, Mor2024}.\\
\indent The temporal coexistence and spectral overlap of intrinsic and defect-bound excitons pose a fundamental challenge for assigning spectral features in the recorded optical spectra. Rigorous discrimination between these two exciton classes is therefore crucial, not only for the accurate interpretation of optical spectra but also for the rational engineering of exciton-based quantum functionalities, ranging from quantum sensing to single-photon emission \cite{WangG2018, Tongay2016, Amani2015, Montblanch2023}.\\
\indent Here, we address this challenge in bismuth triiodide (\bii), a representative vdW-layered semiconductor in which reduced dielectric screening stabilizes a rich manifold of exciton states. By combining photoluminescence (PL) and reflectance experiments and comparing them with the phonon-assisted PL spectrum computed from first principles, we distinguish intrinsic excitons from defect-bound excitons in a regime where dark states overlap with the point-defect emission lines in the recorded spectra.
By integrating state-of-the-art experimental and theoretical approaches, we establish a framework for distinguishing different excitonic species in complex spectra and guiding their targeted use in quantum technologies.
\section{Data analysis and discussion}
\begin{figure}[]
\includegraphics[width=0.57\columnwidth]{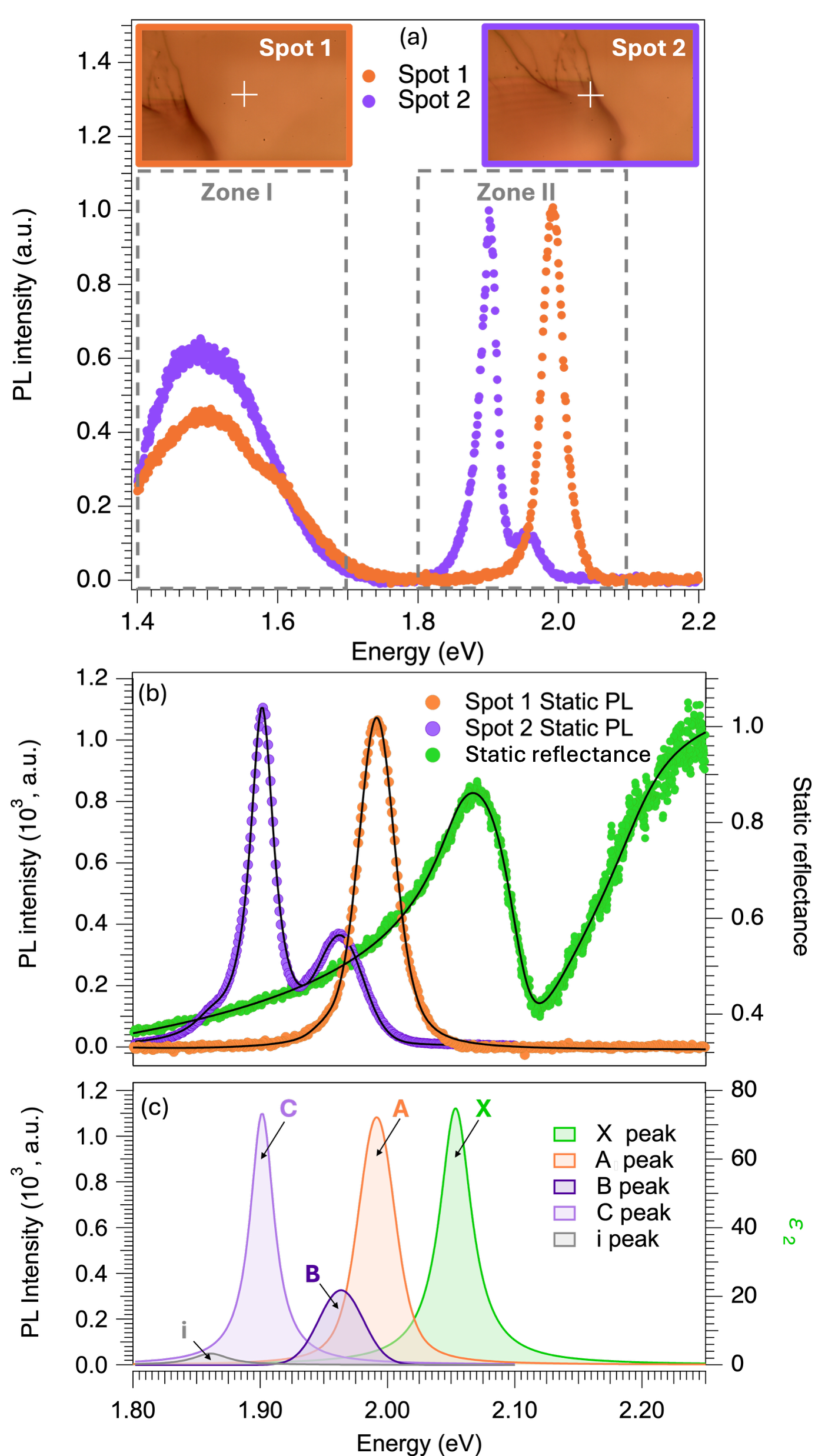}
\caption[]{(a) Top: optical microscope images from a smooth area (Spot 1, orange frame) and a defective region (Spot 2, violet frame).  Bottom: PL intensity spectrum from the two representative spots on the sample. PL is collected at 80 K and under continuous-wave excitation at 3.06 eV. (b) Zoom-in of Zone II. The violet and orange curves are the collected PL intensity, while the green curve is the static reflectance collected at 80 K. The solid lines represent the fitting curves. (c) Comparison between the decoupled contribution to the PL spectrum (A, B and C) in (b) and the bright exciton feature (X). Component A (orange) is associated with Spot 1, while component B and C (dark and light violet, respectively) are associated with Spot 2.
}
\label{FigIntro}
\end{figure}


Layered materials, even when grown as high-quality single crystals, can exhibit a variety of structural imperfections, including flake edges, terraces, surface steps, vacancies, cracks, and other structural defects. As a result, localized exciton states can form and spectrally overlap with intrinsic excitons. Here, we investigate the photoluminescence spectrum of two representative regions of \bii\ sample which are indicated by white crosses in the corresponding optical microscope images at the top of \Fref{FigIntro}(a): spot 1 (orange frame) corresponds to a smooth surface area; spot 2 (violet frame) shows flake edges and structural imperfections. PL measurements were acquired under continuous-wave excitation at 3.06 eV and a temperature of 80 K. The overall PL intensity collected from the defective region was significantly higher than the one measured from the smooth surface (by a factor of 2.32), suggesting strong PL emission from defect states. In \Fref{FigIntro}(a), the PL spectra are normalized to the maximum intensity for further comparison. 
We identify two distinct energy intervals, marked by gray dashed boxes in \Fref{FigIntro}(a): the first spans the [1.4 - 1.7] eV range and is characterized by a very broad feature; the second covers the [1.8 - 2.1] eV range and exhibits distinct sharp peaks. As the intensity of the broad low-energy feature (Zone I) increases in the presence of surface defects, we assigned it to iodine vacancies, in agreement with the literature \cite{Agekyan2022}.
The high-energy PL region (Zone II) is shown on the left axis of \Fref{FigIntro}(b) for a more detailed analysis, as it contains several features that vary significantly from spot to spot. On the smooth surface (Spot 1, orange curve), the PL spectrum is in fact dominated by a single feature A, while in the presence of defects and flake edges (Spot 2, violet curve), two exciton peaks B and C emerge.\\ 
\indent To elucidate the origin of the PL features in energy Zone II, we perform lineshape analysis. The exciton lineshape is determined by homogeneous and inhomogeneous broadening mechanisms that reflect its origin and decay dynamics. Homogeneous broadening arises from intrinsic relaxation processes, including radiative and nonradiative recombination, as well as exciton–phonon interactions, and mainly results in a Lorentzian lineshape. In contrast, inhomogeneous broadening originates from extrinsic variations, such as spatial fluctuations in the local dielectric environment, strain fields and distributions of impurities or defect configurations, and leads to a Gaussian lineshape. Typically, when both homogeneous and inhomogeneous broadenings are present, the Voigt profile is used to reproduce the emission lineshape. In addition, when the exciton is localized at a point-like defect, its emission lineshape typically exhibits a Lorentzian profile \cite{Wu2021,Moody2015,Lifshitz1995}, particularly at low temperature, where phonon-induced dephasing is suppressed and the linewidth is predominantly governed by lifetime-related broadening.\\
\indent We find that in the smooth surface region (Spot 1), A is well fitted by a Voigt function centered at (1.992 $\pm$ 0.001) eV with FWHM = (34 $\pm$ 1) meV (orange structure in \Fref{FigIntro}(c)), suggesting coexisting inhomogeneous and homogeneous broadening. In the defective surface region (Spot 2), B is well fitted by a Gaussian function centered at (1.963 $\pm$ 0.001) eV, with a FWHM of (41 $\pm$ 1) meV (violet features in \Fref{FigIntro}(c)), and C by a Lorentzian one centered at (1.902 $\pm$ 0.001) eV with a FWHM of (23 $\pm$ 1) meV. A weak Gaussian component (i peak) was included in the fit only to account for the low-energy tail of the spectrum.
The Lorentzian lineshape and narrow linewidth of peak C, together with its correlation with the presence of visible surface defects, suggest that it originates from a localized exciton associated with a point-like defect.
In contrast, the origin of peaks A and B remains ambiguous at this point.\\
\indent To further clarify their nature, we complement the PL analysis with reflectance measurements. Unlike PL, the reflectance response is in fact governed by dipole selection rules, allowing us to discriminate between bright excitons and dark or defect-related states.\\
The reflectance spectrum at 80 K is shown  as green circular markers on the right axis in \Fref{FigIntro} (b). By modeling the reflectance spectrum with a Lorentz oscillator model (see details in the Supplemental Materials \cite{notedet} and references \cite{Kaifu1988, Jellison1999, Wooten1972Ch3} therein), we disentangle the real ($\epsilon_1$) and imaginary ($\epsilon_2$) part of the dielectric function and extract the absorption peak associated with the lowest-energy bright exciton (labeled as X in \Fref{FigIntro} (c)). This bright exciton feature dominates the $\epsilon_2$ response and is centered at (2.050 $\pm$ 0.005) eV, with a width of (35 $\pm$ 1) meV, in agreement with the literature \cite{Kaifu1988, Lifshitz1995, Gosetti2024}.\\
\indent We note that all PL peaks are red-shifted with respect to the bright exciton X observed in reflectance. In particular, the red shift amounts to 60 meV for the highest-energy structure (A) and increases up to 90 meV for the C structure. 

In low dimensional semiconductors, a red shift, known as Stokes shift, can be attributed to the fine structure of the bright exciton \cite{Kuno1997, Ma2023}. In the absorption spectrum, the peak is due to the bright exciton, which dominates any phonon-assisted contributions from dark states because of its larger oscillator strength. In PL, the emission intensity is proportional to the exciton population, and therefore the low-energy signal is exponentially enhanced. In indirect semiconductors, the phonon replicas of recombining dark excitons lie below the bright exciton, and therefore are generally the only ones visible. As a result, the absorption and PL peaks are inherently Stokes-shifted with partial spectral overlap, and the PL spectrum typically exhibits a narrower linewidth. Given the Stokes shift of 60 meV between the X and A excitons and their FWHM of 35 meV and 34 meV, respectively, we infer that the A feature cannot be ascribed to the X bright exciton. A similar conclusion holds for the B and C emission peaks, whose energy separation from X is even larger.

\begin{figure*}[]
\includegraphics[width=1\columnwidth]{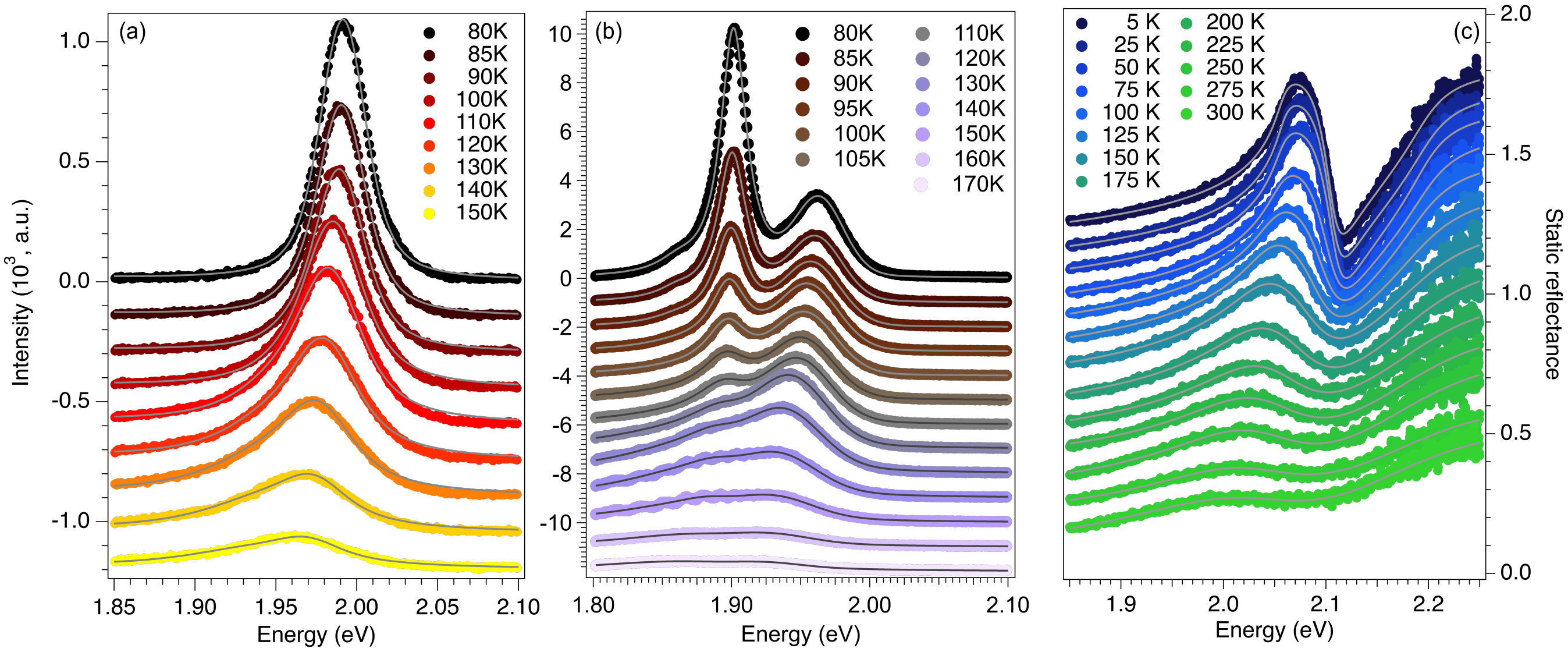}
\caption[]{(a) PL spectra collected at several temperatures spanning from 80 K to 150 K from Spot 1. (b) PL spectra collected at several temperatures from 80 K to 170 K from Spot 2.  (c) Static reflectance spectra collected at several temperatures from 5 K to 300 K. Fitting curves are inserted as solid lines.}
\label{PLAbsData}
\end{figure*}
 
In order to shed light on the nature of the emissive features, the temperature evolution of the PL and the static reflectance of \bii\ is shown in \Fref{PLAbsData}. On the smooth surface (panel (a)), the sharp, intense, and symmetric A peak of the PL spectra shifts towards lower energies, and becomes broader and asymmetric with increasing temperature. This temperature-dependent evolution is well reproduced by a Voigt fit of peak A, with a minor Gaussian contribution (B' peak) accounting for the spectral asymmetry (see \cite{notedet} and Fig. S1 for details for the analysis). In the defected region (\Fref{PLAbsData} (b)), as the temperature increases, the C peak rapidly decreases in intensity and broadens significantly, while the B peak shows a comparatively smaller loss of intensity but a more pronounced redshift. As a result, the two peaks become nearly indistinguishable above 150 K.
In the equilibrium reflectance spectra (\Fref{PLAbsData} (c)), the X exciton peak is sharp and well-separated from the onset of the conduction band at low temperatures, while it broadens and weakens with increasing temperature \cite{brandt2015, Mor2021, Gosetti2024}.

\begin{figure}[b]
\includegraphics[width=0.7\columnwidth]{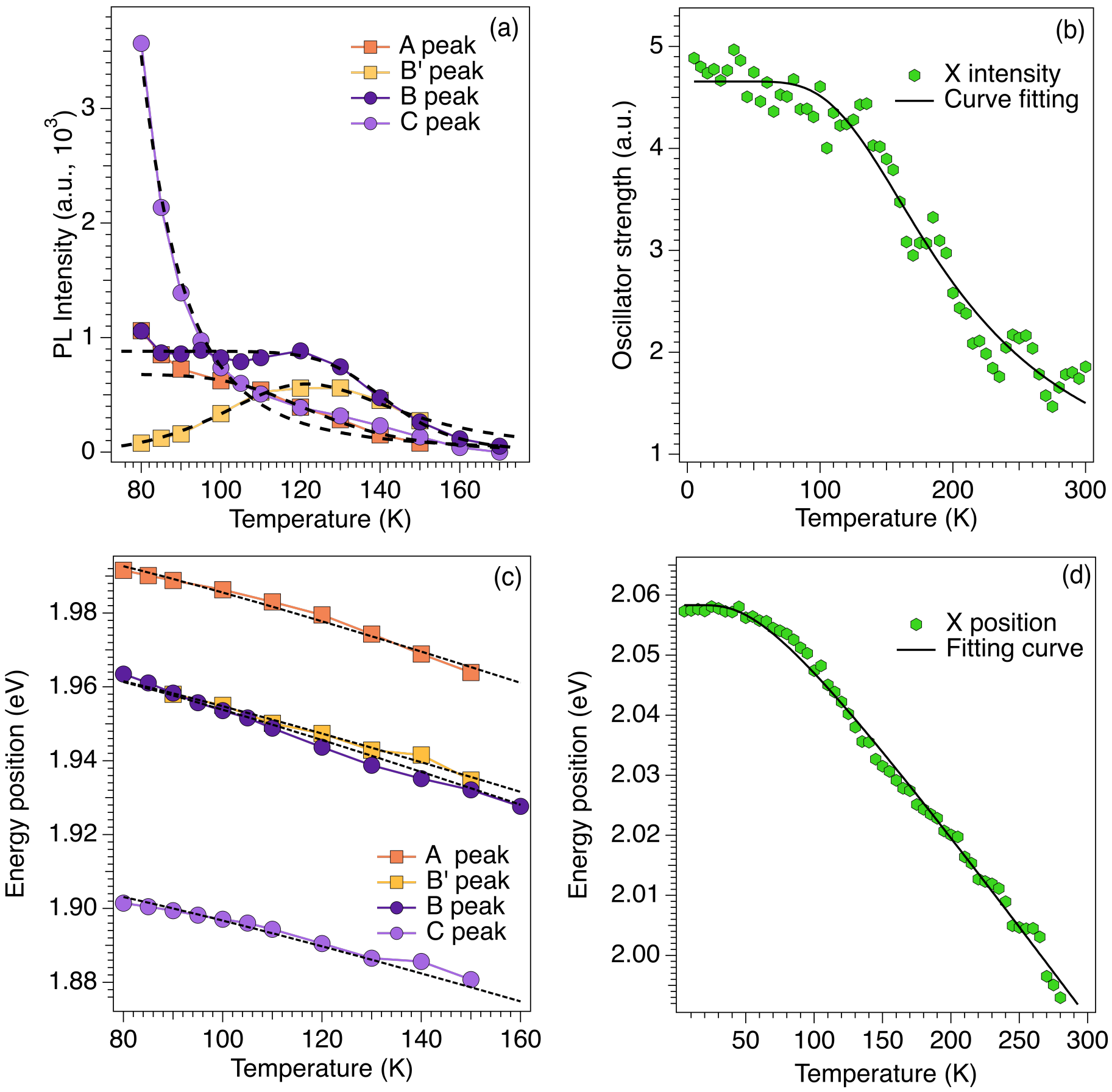}
\caption[]{Temperature evolution of (a) A, B, B' and C intensities, (b) X intensity, (c) A, B, B' and C central energy positions, and (f) X central energy position. Fitting curves are inserted as dashed and solid black lines.}
\label{Analysis_1}
\end{figure}

\Fref{Analysis_1} reports the temperature evolution of the peak intensities (a, b) and energies (c, d) obtained from the spectral interpolation, together with the corresponding fit curves.
The intensity of the X bright exciton (\Fref{Analysis_1} (b)) is constant up to about 100 K and then decreases with temperature increasing. This behavior is expected for intrinsic excitons and has been interpolated by the Arrhenius equation: 
\begin{equation}
    I= \frac{I_0}{1+B e^{-\frac{E_{Q}}{k_BT}}}
    \label{Eq1}
\end{equation}
where $I_0$ is the intensity at T = 0 K, B is a multiplicative constant that describes the ratio between the radiative and non-radiative decay rates and $k_B$ is the Boltzmann constant.
Finally, the quenching activation energy $E_{Q}$  provides an estimate of the exciton binding energy of (60 $\pm$ 10) meV, in agreement with the literature \cite{Huang2025,Cervantes-Villanueva2024}.

The PL peak intensities (\Fref{Analysis_1} (a)) show distinct temperature evolutions, pointing to different origins for corresponding excitons. Exciton A (red) shows a monotonically decrease in its intensity with a change in the slope at about 100 K. Conversely, exciton B' (yellow) is nearly absent at low temperatures, emerges around 100 K, reaches its maximum intensity near 130 K, and subsequently decreases (see Fig. S1 in \cite{notedet}). The B exciton (dark violet) shows an initial constant behavior and starts to decrease at about 130 K. Meanwhile, the intensity of exciton C (light violet) decreases rapidly and becomes negligible at high temperature when the intensity of B exciton increases.
The analysis of the A, B, and C excitons was carried out following the same approach used for the bright exciton, i.e. using Eq. \ref{Eq1}. 
The estimated binding energy of A exciton is (120 $\pm$ 10) meV, larger than the binding energy of the X exciton. B has a binding energy of (200 $\pm$ 10) meV, for C we can only evaluate an upper limit of (50 $\pm$ 10) meV.
Since Eq. \ref{Eq1} includes only thermally-activated exciton quenching processes, it cannot reproduce the temperature-dependent increase in the B exciton intensity, which points to an additional thermally-activated radiative channel. Accordingly, we employ the modified expression of the Arrhenius equation \cite{Huang2025}:

\begin{equation}
     I= I_0\frac{1+Ae^{-\frac{E_{A}}{k_BT}}}{1+B e^{-\frac{E_{Q}}{k_BT}}}
    \label{Eq1b}   
\end{equation}

\noindent which includes an additional exponential term, where $E_{A}$ is the activation energy for the thermally activated radiative channel.
Using Eq. \ref{Eq1b}, we find $E_{A}$ = (50 $\pm$ 10) meV and $E_{Q}$ = (133 $\pm$ 10) meV for the B' exciton.

The temperature dependence of the exciton energy results from the combined effects of band-gap renormalization and the temperature dependence of the exciton binding energy, both related to the electron–phonon interaction and the temperature-dependent phonon population. This behavior can be described phenomenologically as \cite{ODonnell1991}:

\begin{equation}
    E(T)=E(0)- S \braket{\hbar\omega} \left[ coth \left( \frac{\braket{\hbar\omega}}{2 k_B T} \right)-1\right]
    \label{eq:Ex_temp2}
\end{equation}
where $E(0)$ is the exciton energy at zero temperature, $S$ is the exciton-phonon coupling strength and $\braket{\hbar\omega}$ is the average phonon energy, which is related to the Debye temperature $\Theta$ as follows: $\braket{\hbar\omega}=k_B\Theta$.\\
\indent Across the investigated temperature range, we observe a redshift of all exciton peaks (\Fref{Analysis_1}(c) and (d)).
Quantitatively, we obtained for the X bright exciton the following quantities: $E(0)$ = (2.06 $\pm$ 0.02) eV, $S$ = 1.8, $\braket{\hbar\omega}$ = (15.2 $\pm$ 1.7) meV, $\Theta$ = (176 $\pm$ 20) K. We note that $\braket{\hbar\omega}$ is close to the A$_g$ phonon energy of 14 meV of \bii, and $S$ is comparable to values reported in the literature for similar layered systems (TMDs) \cite{Tan2022}.\\
\indent To describe the temperature evolution of the PL peak energies, we use Eq. \ref{eq:Ex_temp2} with $\braket{\hbar\omega}$ fixed at the $A_g$ photon energy (14 meV). The zero-temperature energy for A, B', B and C are (2.00 $\pm$ 0.01) eV, (1.97 $\pm$ 0.01) eV, (1.97 $\pm$ 0.01) eV and (1.91 $\pm$ 0.01) eV, respectively.
We note that B and B' have the same $E(0)$ and their intensity decrease at high temperatures following the same trend, supporting their assignment to the same exciton transition. Moreover, the coupling strength for all PL excitons ranges from 2.42 to 2.85, significantly exceeding that of the reflectance X peak, and supporting the dark, namely phonon-assisted, origin of the exciton peaks observed in the PL spectra.\\  
\begin{figure}    
\includegraphics[width=0.7\columnwidth]{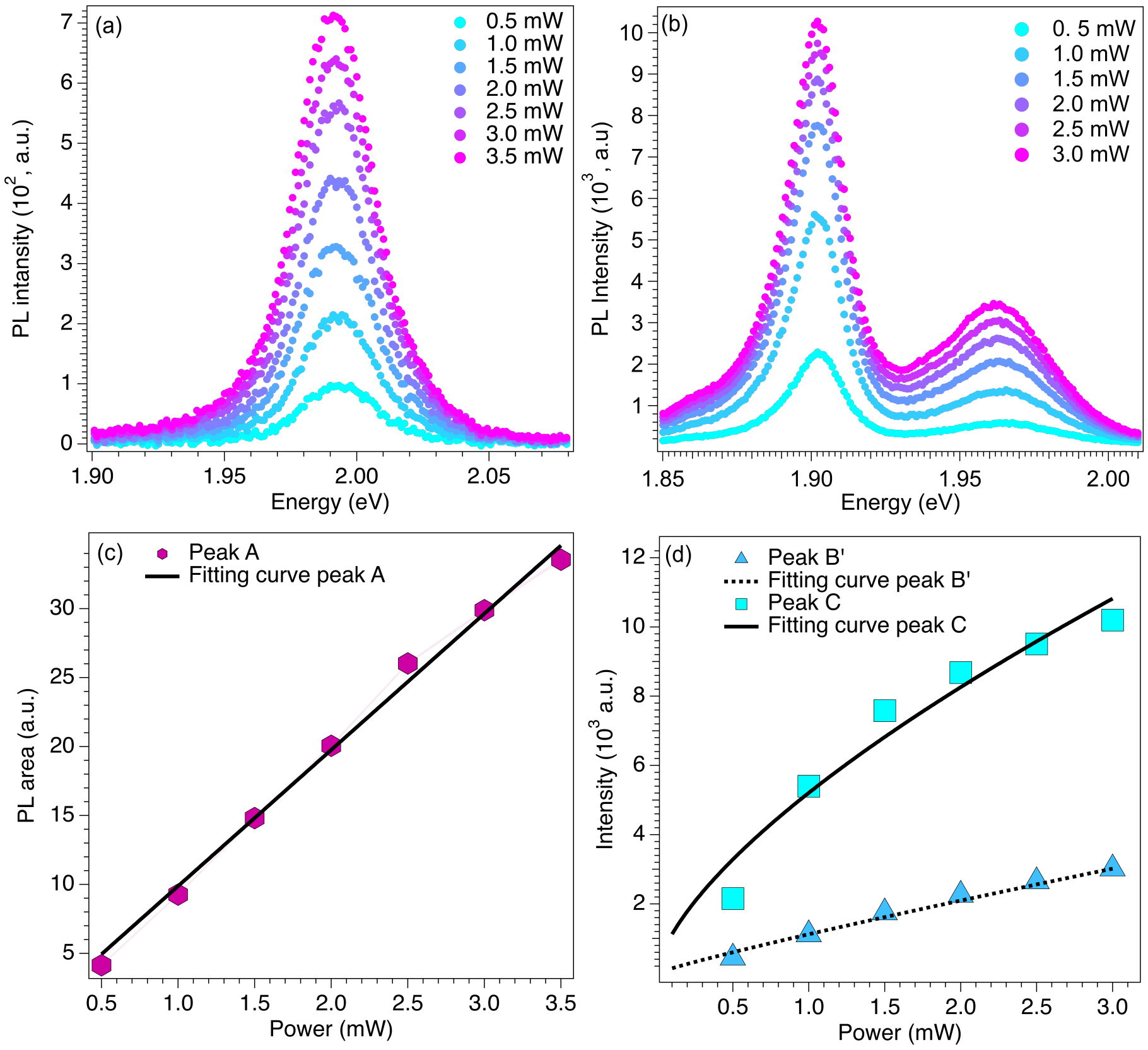}
\caption[]{(a) Power evolution of the PL spectra collected from Spot 1 under 3.06 eV excitation at 80 K.  (b) Power evolution of the PL spectra collected from Spot 2 under 3.06 eV excitation at 80 K. (c) Power dependent evolution of Peak A area (purple markers). (d) Power dependent evolution of Peak B' area (blue markers) and Peak C (light blue markers).}
\label{Analysis_2}
\end{figure}
Finally, excitation-power-dependent PL measurements were performed to identify possible excitons bound to point-like defects. Such exciton emission is expected to saturate at high excitation power, giving rise to a sublinear dependence of the energy-integrated PL intensity on excitation power. Measurements were performed at low temperature (80 K) on both Spots 1 and 2, as shown in \Fref{Analysis_2}(a) and (b), respectively.
In the flat region (Spot 1), the energy-integrated PL intensity of the A exciton increases with excitation power, while its spectral shape and energy remain unchanged (\Fref{Analysis_2} (a)).
Fitting the intensity with a power-law function, $I \propto  P^{\gamma}$, where $P$ is the excitation power, yields $\gamma=(1 \pm 0.05)$  (\Fref{Analysis_2}(c)), consistent with the intrinsic nature of the A exciton. 
Nevertheless, we note that the A exciton exhibits a Stokes shift of approximately 60 meV and a stronger exciton–phonon coupling than the bright X exciton observed in reflectance, indicating that the two excitons have distinct physical origins.
Applying the same analysis to the C and B  exciton intensities yields $\gamma=(0.66\pm0.05)$ and $\gamma=(1.12\pm0.05)$, respectively, (\Fref{Analysis_2}(d)). The sublinear power dependence of the C exciton is consistent with emission from excitons bound to point-like defects, whereas the nearly linear behavior of the B exciton indicates a different degree of localization of the bound defect.\\
\indent This distinction between intrinsic and defect-bound excitons is corroborated by the
phonon-assisted PL spectrum of bulk BiI$_{3}$ calculated from first principles. Starting from the electronic structure obtained with density functional theory (DFT), we compute the GW quasiparticle energies and solve the Bethe-Salpeter equation (BSE) for excitons at different center-of-mass momenta $\mathbf{Q}$. We use density functional perturbation theory (DFPT) to obtain the phonon dispersion and the electron-phonon matrix elements. We then combine these matrix elements with the exciton amplitudes to obtain the exciton-phonon coupling matrix elements that enter the PL spectrum, following Ref.~\cite{Zanfrognini_PLtheo}. Further computational details are given in the Supplemental Materials \cite{notedet} (See also references \cite{giannozzi2009quantum, giannozzi2017advanced, giannozzi2020quantum, perdew1996generalized, grimme2010consistent, grimme2011effect, van2018pseudodojo, Cervantes-Villanueva2024, nason1995growth, monkhorst1976special, marini_yambo_2009, sangalli2019many, marsili2021spinorial, stan2009levels, PPA_yambo, strinati1988application, Murali2026, PhysRevLett.122.187401, PhysRev.94.1558, Zanfrognini_PLtheo, Lechifflart_PLtheo, Pillai_PLtheo} therein). 
\begin{figure}[b!]    
\includegraphics[width=0.7\columnwidth]{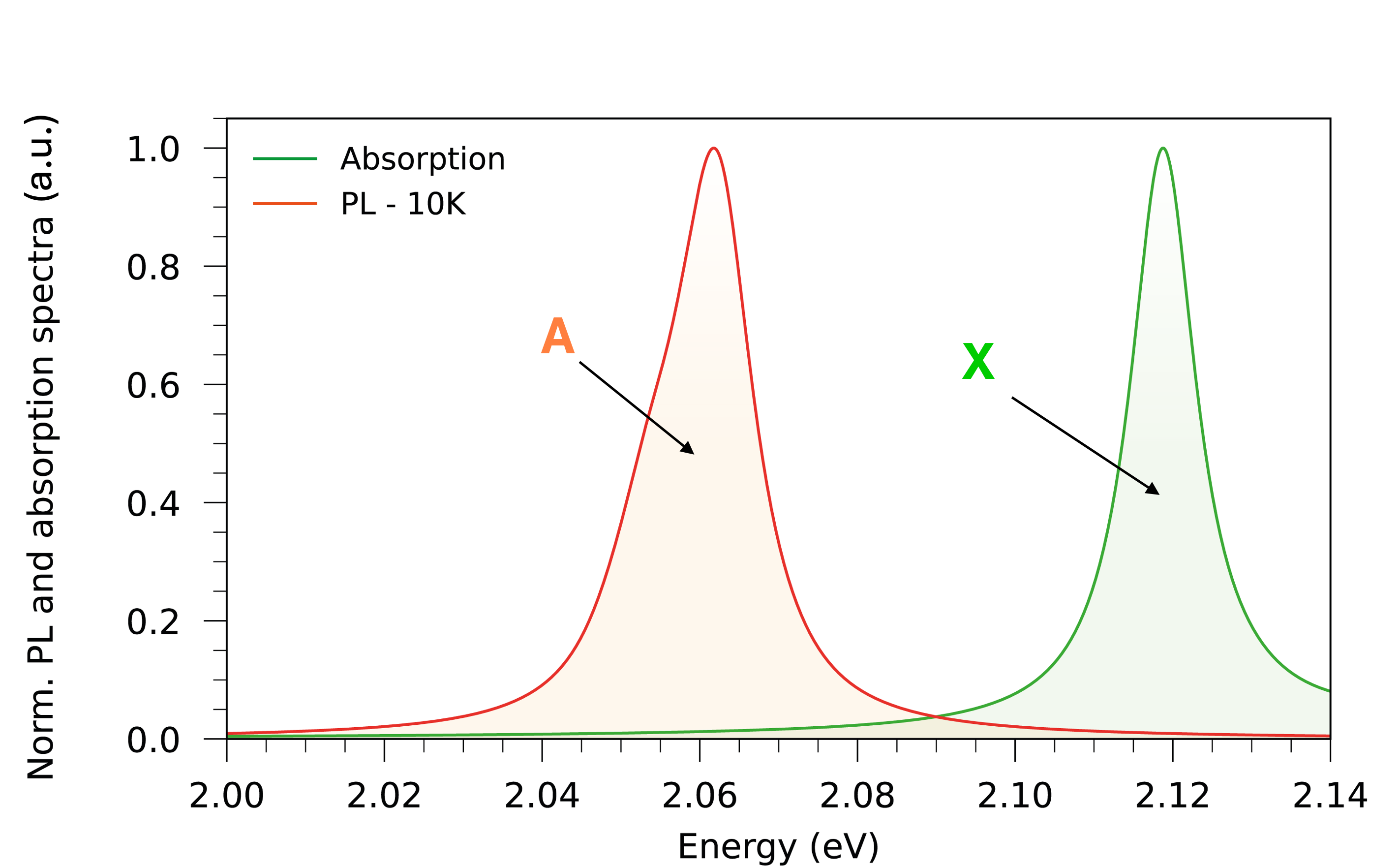}
\caption[]{Optical absorption (green) and phonon-assisted PL at 10 K (orange) calculated from first principles for bulk BiI$_{3}$. Each spectrum is normalized to its own maximum. The PL peak at 2.06 eV lies approximately 60 meV below the first bright exciton at 2.12 eV.}
\label{TheoPL}
\end{figure}
\indent In \Fref{TheoPL} is depicted the calculated optical absorption and phonon-assisted PL spectra of BiI$_{3}$, each normalized to its maximum. The first absorption peak, at 2.12 eV, corresponds to a bright exciton with a binding energy of 140 meV relative to the direct GW gap, in agreement with Ref.~\cite{Cervantes-Villanueva2024}. This exciton dominates the absorption response  \cite{Mor2021, Mor2024, Gosetti2024,Cervantes-Villanueva2024} and is assigned to the X peak observed in static reflectance. At 10 K, the calculated PL spectrum peaks near 2.06 eV and is dominated by the phonon-assisted recombination of the lowest-energy dark exciton at center-of-mass momentum $\mathbf{Q}=$L, reported in Ref.~\cite{Cervantes-Villanueva2024}, via its coupling with the low energy E$_{g}$ phonon mode at approximately 4 meV \cite{Cervantes-Villanueva202x}.
The calculated separation of approximately 60 meV between the absorption and PL maxima closely matches the separation measured between X and A peaks at 80 K shown in \Fref{FigIntro}. Aligning the calculated bright exciton with X peak therefore places the calculated PL maximum at approximately 1.99 eV, coincident with A feature. The calculation thus accounts for A peak through an intrinsic emission channel. 
Together with the stronger exciton-phonon coupling extracted from the temperature dependence of A peak compared with X feature, these results support the assignment of A to phonon-assisted recombination of the lowest-energy momentum-dark exciton and, consequently, of the C and B (B') features to excitonic states of non-intrinsic origin.\\
\indent To summarize the experimental evidence for the C exciton, its Lorentzian lineshape, the small upper limit of its binding energy, the rapid quenching of its emission with increasing temperature, and the sublinear excitation-power dependence of its PL intensity consistently indicate that it is localized at point-like defects. 
The origin of the B (B') exciton is less straightforward to establish. 
B and B' share common zero-temperature energy, Gaussian lineshape, and thermal quenching at high temperatures, indicating that they arise from the same exciton state. Moreover, the nearly linear excitation-power dependence confirms their exciton character, whereas their large Stokes shift, enhanced exciton–phonon coupling, and absence in the reflectance spectrum rule out their assignment to dipole-allowed excitons. These observations indicate that B (or B') originates from an exciton bound to a shallow defect, whose localization is considerably weaker than that responsible for the C exciton. The different Gaussian and Lorentzian lineshapes of B and C, respectively, together with their distinct thermal behaviors, further demonstrate that the two emissions originate from different classes of trapping centers. This interpretation is further supported by the spatial dependence of the PL.\\ 
\indent In the defective region, where shallow trapping centers are already abundant, excitons are efficiently captured even at low temperature, giving rise to the B emission. By contrast, the flat region is initially dominated by the intrinsic dark exciton A, while B' emerges only as the temperature increases. As thermal energy enhances exciton mobility through coupling to lattice vibrations, excitons become progressively delocalized and can diffuse over larger distances, increasing their probability of being captured by shallow defects. This thermally assisted trapping naturally explains the gradual appearance of B in the flat region. \\
\begin{figure}    
\includegraphics[width=0.7\columnwidth]{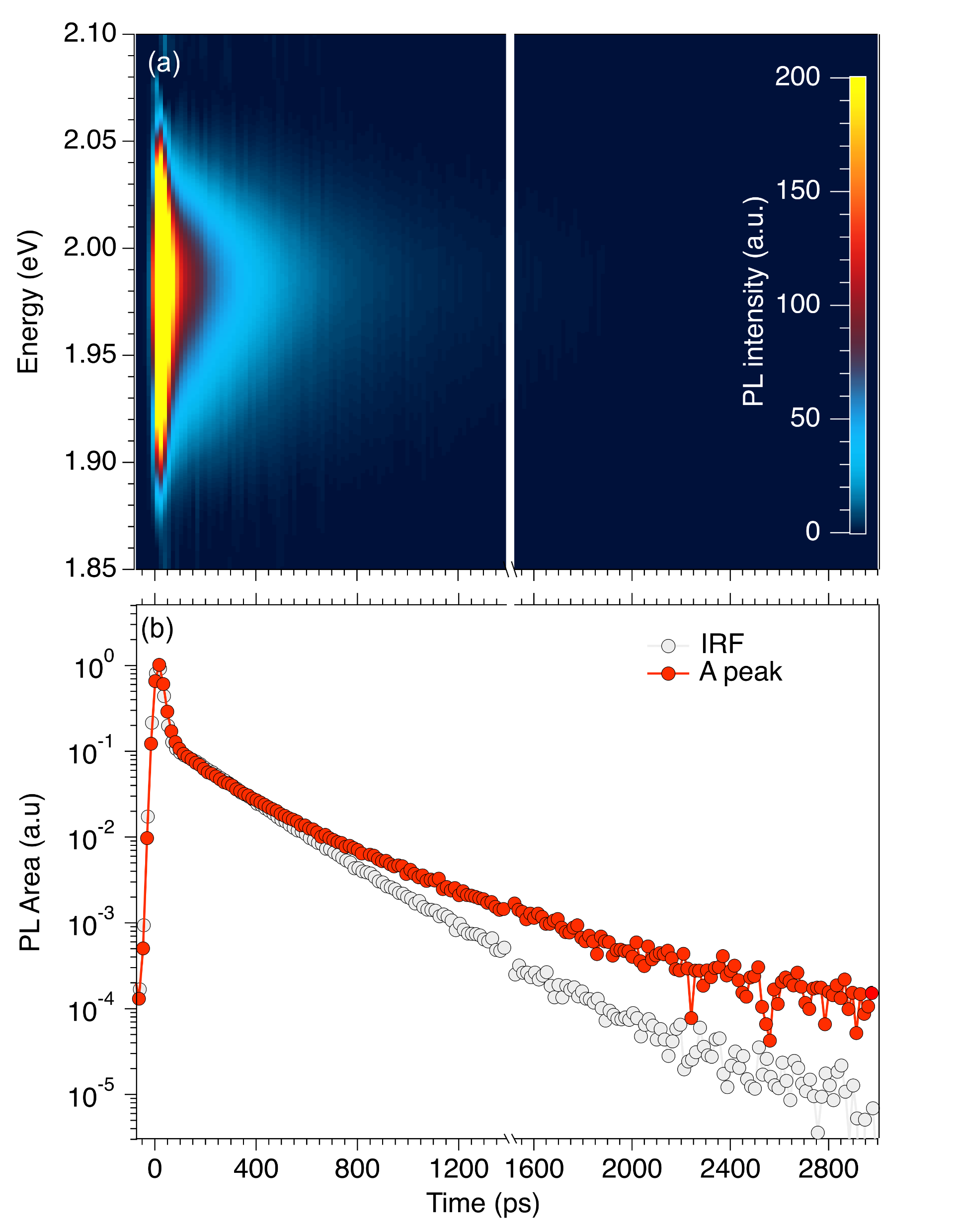}
\caption[]{(a) Time resolved and energy resolved PL measurements of \bii\, collected with 3.1 eV photon energy and with power 0.2 mW. (b) Time-evolution of PL (red markers) and instrument response function (IRF, grey markers).}
\label{TrPLDataAndAnalysis}
\end{figure}
\indent Having identified the A excitons as the only intrinsic dark exciton of \bii\ in the visible spectral range, we finally perform time-resolved PL measurements on the flat regions of the sample to assess its potential for exciton-based applications. 
\Fref{TrPLDataAndAnalysis}(a) shows the time and energy-resolved PL intensity as false color map. An emission feature centered at 1.98 eV is observed, in agreement with the energy of the A exciton. The energy-integrated signal exhibits an initial fast decay within approximately 50 ps, followed by a slower component.
This behavior is more clearly illustrated in \Fref{TrPLDataAndAnalysis}(b), which reports the time-resolved integrated PL intensity (red circles) together with the instrument response function (IRF, grey circular markers) for comparison. 
The two curves clearly separate for delays longer than approximately 600 ps, indicating the emergence of a long-lived emission component with a characteristic lifetime on the order of few nanoseconds, in agreement with previous reports \cite{Tiwari2018, brandt2015}. We attribute this long-lived component to the suppression of extrinsic defect-related recombination at long delay times, enabling the intrinsic dark-exciton emission channel to dominate \cite{brandt2015}.

\section{Conclusions}
In conclusion, identifying the microscopic origin of the different exciton emission is a prerequisite for the rational design of exciton-based quantum technologies. Intrinsic bright and dark excitons provide robust quantum probes of the local environment owing to their strong sensitivity to external perturbations. Shallow defect-bound excitons, in turn, offer a route to engineer localized exciton states while preserving much of their intrinsic character. Strongly localized defect excitons constitute promising platforms for highly localized light emission and, potentially, deterministic single-photon sources. By establishing clear spectroscopic fingerprints for each exciton species, our work provides a framework for their selective identification and exploitation in future quantum sensing, quantum photonics, and exciton-device applications.

\section*{Acknowledgments}
S.P. acknowledges partial support from D.1 and D.2.2 grants of the Universitá Cattolica del Sacro Cuore.
M.K. thanks the Division of Materials Sciences and Engineering, Office of Basic Energy Sciences, U.S. Department of Energy (DOE) under Award DE-SC0014334 for financial support of this work.

\bibliographystyle{naturemag}
\bibliography{BiI_bib.bib}
\end{document}